\documentclass[12pt]{article}
\usepackage[a4paper]{geometry}
\usepackage{enumerate}
\usepackage{mathtools}
\usepackage{amsmath}
\usepackage{graphicx}
\usepackage{epsfig}
\usepackage{sidecap}
\usepackage{enumerate}
\usepackage{hyperref,stackrel}
\usepackage[normalem]{ulem}
\usepackage[bottom]{footmisc}
\usepackage{color}
\usepackage{enumerate}
\usepackage{bm}
\usepackage[utf8]{inputenc}
\usepackage{amsmath}
\usepackage{amsfonts}
\usepackage{amssymb}
\usepackage{graphicx}
\usepackage{enumitem}
\usepackage{authblk}
\usepackage{hyperref}
\usepackage [english]{babel}
\usepackage{color}
\usepackage{braket}
\usepackage[autostyle]{csquotes}
\MakeOuterQuote{"}

\begin{document}

\title{ Complementarity relations of delayed-choice quantum eraser in the presence of quantum obstacle}

\author[1]{Vanshika Yadav}
\author[1,*]{Sandeep Mishra}
\affil[1]{Jaypee Institute of Information Technology, Sector-62, Noida -201309, India}
\affil[*]{Corresponding author: sandeep.mtec@gmail.com}
\maketitle

\begin{abstract}

 We investigate a delayed-choice quantum eraser in the presence of a quantum obstacle using a four-qubit quantum circuit. By preparing the obstacle in a superposition of absent and present states, we demonstrate a continuous transition between coherent and path-distinguishable regimes. We show that obstacle-induced interactions suppress interference even without absorption, while post-selected idler measurements recover high-visibility fringes with opposite phases. Wave-particle complementarity is quantified through visibility and path distinguishability using unambiguous quantum state discrimination. We further establish an extended triality framework incorporating visibility, predictability, and quantum entanglement. Analytical predictions are validated through quantum hardware experiments. Our results provide a quantum-information-based view of measurement, entanglement, interference and interaction-free detection as interwoven in a delayed-choice interferometric setup.

\end{abstract}


\section{Introduction}

Quantum superposition is one of the principal features of quantum mechanics due to which quantum systems exhibit the phenomenon of interference \cite{arndt1999wave,pedalino2026probing}. However, the effect of interference can only be observed if the quantum system is allowed to evolve through two or more alternatives that cannot be distinguished by measurement, otherwise the interference is lost. This loss and subsequent restoration of interference under different measurement arrangements forms an important area of study for understanding the foundations of quantum mechanics and is closely related to the advancements in the area of quantum technology. This concept was formalized as  Bohr's principle of complementarity, according to which wave-like interference and particle-like path information cannot be known simultaneously with arbitrary precision \cite{Bohr1928}. In an interferometer, interference is observed only when the available alternatives remain indistinguishable. However, any measurement that reveals the path information reduces or even removes the interference pattern. This complementary relationship between path distinguishability and fringe visibility was later expressed quantitatively by Englert through a relation \cite{englert1996fringe} 
\begin{equation}
    V^2+D^2\leq 1,
\end{equation}
where $V$ denotes fringe visibility and $D$ denotes path distinguishability. This dependence establishes a quantitative connection between coherence and path information and has become a standard framework for analyzing wave-particle duality \cite{bera2015duality,mishra2019decoherence,starke2026bohr}.

One of the major contributions to the development of quantum complementarity was made by Wheeler through his delayed choice gedanken experiment \cite{WHEELER1978}. Wheeler's ideas contributed a new perspective on wave-particle duality by considering that the choice of how to observe a quantum system could be made even after the particle had already entered the setup \cite{WHEELER1978,wheeler2014quantum}. Wheeler suggested that the choice between observing wave-like interference and particle-like path information need not be made before the quantum particle enters an interferometer. Surprisingly, this decision can be delayed until a later stage of experiments; once the photons have already progressed through the path of the interferometric setup, the measurement basis could still be selected at a later stage. Experimental realizations subsequently validated this prediction \cite{Peruzzo,tang2012,ma2016delayed} and confirmed that delayed measurement choices do not imply retrocausal effects. Instead, they highlight the contextual character of quantum mechanics, where the observable properties of a system emerge in accordance with the measurement framework employed
\cite{qureshi2021delayed,qureshi2020demystifying,ellerman2015delayed,kastner2013transactional}.

The relation between which-way information and interference was further clarified by the quantum eraser framework introduced by Scully and Druhl \cite{scully1982quantum}. In a quantum eraser experiment, the which-way information is first encoded into an additional degree of freedom and later erased through an appropriate measurement basis. The overall ensemble exhibits no interference; conditional sub-ensembles are sorted according to the erasure outcome, and recover complementary interference fringes. Further experimental implementations confirm the quantum eraser mechanism and establish its connection to entanglement and quantum correlation \cite{herzog1995complementarity,ma2013quantum,yu2026experimental}. The delayed-choice quantum eraser \cite{kim2000} is a combination of two concepts: one is from the work of Wheeler's delayed-choice proposal and the other from the quantum eraser. Here, selection of the measurement basis for which-way detector is made only after the signal particle has been registered. Although no interference is visible in the complete set of detection events, interference fringes can be recovered within appropriately post-selected coincidence sub-ensembles. These observations show that the reappearance of interference is a consequence of quantum correlations and availability of information rather than any retroactive influence of future measurement on past events \cite{kim2023observations,qureshi2020demystifying,qureshi2021delayed,ashby2016delayed,kastner2019delayed}. Recently, delayed-choice quantum erasure experiment  has been examined from the perspective of quantum information theory and has been successfully implemented using quantum circuit models, confirming new insights into complementarity, entanglement, and quantum measurement processes \cite{chiou2024complementarity,awasthi2026unified,amico2020simulation,cruz2021testing}.

A particularly intriguing consequence of quantum measurement is the concept of interaction-free measurement, first explained by Elitzur and Vaidman \cite{elitzur1993quantum}. This approach makes it possible to determine the presence of an object without requiring a direct interaction between the object and the detected quantum particle. The classical approach involves a highly sensitive bomb placed at one of the arms of Mach-Zehnder interferometer. Under suitable conditions, a detection at a port that would normally remain dark provides evidence for the bomb presence, even though the particle has not encountered with bomb and triggered an explosion. This work has attracted significant interest because it shows how quantum interference can reveal information about a system in an appropriate way, thereby offering deeper insight into the foundation of quantum mechanics \cite{kwiat1995interaction}.

Recent progress in quantum computing has made it possible to describe and analyze interferometric and quantum-optical effects in the form of quantum circuits. In this framework, qubits and controlled unitary operations offer a versatile way to investigate complementarity, delayed-choice experiments, quantum erasure, and interaction-free measurement. Previous works have shown that quantum-circuit models can capture the key behavior, coherence, and measurement ouṭcomes \cite{chiou2024complementarity,awasthi2026unified,amico2020simulation,cruz2021testing}. Continuing with this approach of understanding the counterintuitive principles of quantum mechanics via use of quantum circuits, in this work we examine a delayed-choice quantum eraser experiment in the presence of a quantum obstacle as shown in Fig. \ref{fig:optical_setup}. We model this optical experiment by introducing a four-qubit quantum circuit. The signal qubit encodes the interferometric path degree of freedom, while the idler qubit carries the corresponding which-way information. The obstacle qubit represents the absence and presence of the quantum obstacle, and an additional ancilla qubit is used to mark the absorption events. This circuit model enables the obstacle itself to be prepared in a coherent superposition of absent and present states, thereby introducing the conventional interaction-free measurement scheme from a classical object setting to a perfectly quantum domain. We obtain analytical expressions for detector probabilities, absorption probabilities, interference visibility and complementarity quantifiers in terms of the obstacle superposition parameter. This explains that a quantum obstacle serves as a tunable element that continuously interpolates between coherent interference and full which-way distinguishability. We investigate both ensemble-level and post-selected sub-ensemble statistics, highlighting their connection with complementarity and triality relations. The results offer a quantum-information-based view of measurement, entanglement, interference and interaction-free detection as interwoven in a delayed-choice interferometric setup. 

The rest of the paper is structured as follows: Section \ref{sec:theory} introduces the optical delayed-choice quantum erasure experiment and its equivalent quantum circuit representation. Section \ref{sec:mathematical} provides a rigorous mathematical analysis of the complementarity relations involving visibility and path distinguishability. \ref{sec:triality_relations} provides an analysis of triality relations between predictability, visibility and entanglement. Section \ref{sec:ibm_verification} discusses the results obtained by running the circuit on quantum hardware. Finally, the paper is concluded in Section \ref{sec:conclusion}.

\section{Theoretical model } \label{sec:theory}

\begin{figure}[h]
     \centering
     \includegraphics[width=0.85\textwidth]{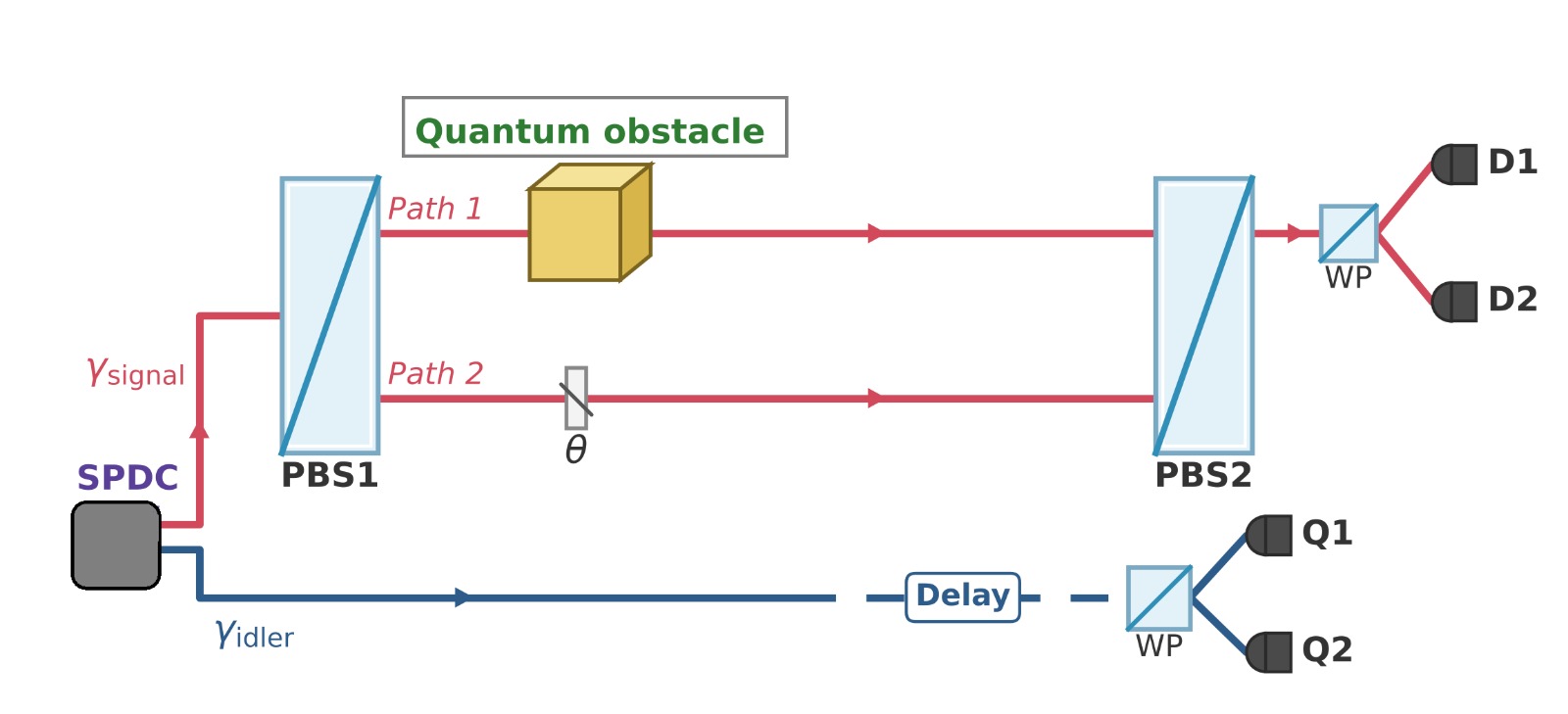}
     \caption{(Color online) Optical setup of the delayed-choice quantum eraser experiment with a quantum obstacle.}
     \label{fig:optical_setup}
 \end{figure}

Delayed-choice quantum eraser was proposed by Scully and Druhl \cite{scully1982quantum} in 1982, and in this work we extend their approach to consider a similar experiment but in the presence of a quantum obstacle. The schematic of the optical experimental setup is illustrated in Fig. \ref{fig:optical_setup}. Laser light falls on a non-linear crystal such as BBO or PPKTP leading to generation of entangled photons $\frac{1}{\sqrt{2}}\{\ket{HV}+\ket{VH}\}$ via spontaneous parametric down conversion (SPDC) process. The signal and the idler photons have orthogonal polarization with respect to each other. The signal photon is allowed to pass through a polarizing beam splitter (PBS). Since the signal photon can have either horizontal polarization ($\ket{H}$) or vertical polarization $\ket{V}$, so the signal photon can either take the upper path or lower path of the Mach–Zehnder interferometer. Due to this, the path degree of freedom of signal photon gets entangled with the polarization degree of freedom of the idler photon. The two paths of the signal photon are combined again at the second PBS. The signal photon then passes through a Wollaston prism (WP) and then recorded at detectors $D_1$ or $D_2$. Wollaston prism splits signal beam into two mutually perpendicular, linearly polarized beams. Meanwhile, the idler beam is allowed to pass through a delayed choice measuring device which again consists of a Wollaston prism and two detectors $Q_1$ or $Q_2$. The idler photon contains the which-way information of the signal photon and the clicking of the detectors $D_1$ or $D_2$ depends upon how the idler photon is measured. If the idler photon is measured in $\{\ket{H},\ket{V}\}$ basis then no interference is observed in signal beam but if the idler beam is measured in  $\{\ket{+}=\frac{\ket{H}+\ket{V}}{\sqrt{2}},\ket{-}=\frac{\ket{H}-\ket{V}}{\sqrt{2}}\}$ basis, the interference is again observed in the signal beam. So, the interference of the signal beam depends on whether we are extracting or destroying the which-way information of the signal photon. In our extension of the delayed-choice quantum eraser experiment, we introduce a quantum obstacle in one of the paths of the Mach–Zehnder interferometer. The quantum obstacle has the property to be in the superposition of present and absent state. If, the quantum obstacle is present then it will interact with the signal photon and thus extracts the which-way information. In the absence of quantum obstacle, the thought experiment exactly replicates the broader contours of delayed-choice quantum eraser. 
  \begin{figure}[htbp]
     \centering
     \includegraphics[width=0.85\textwidth]{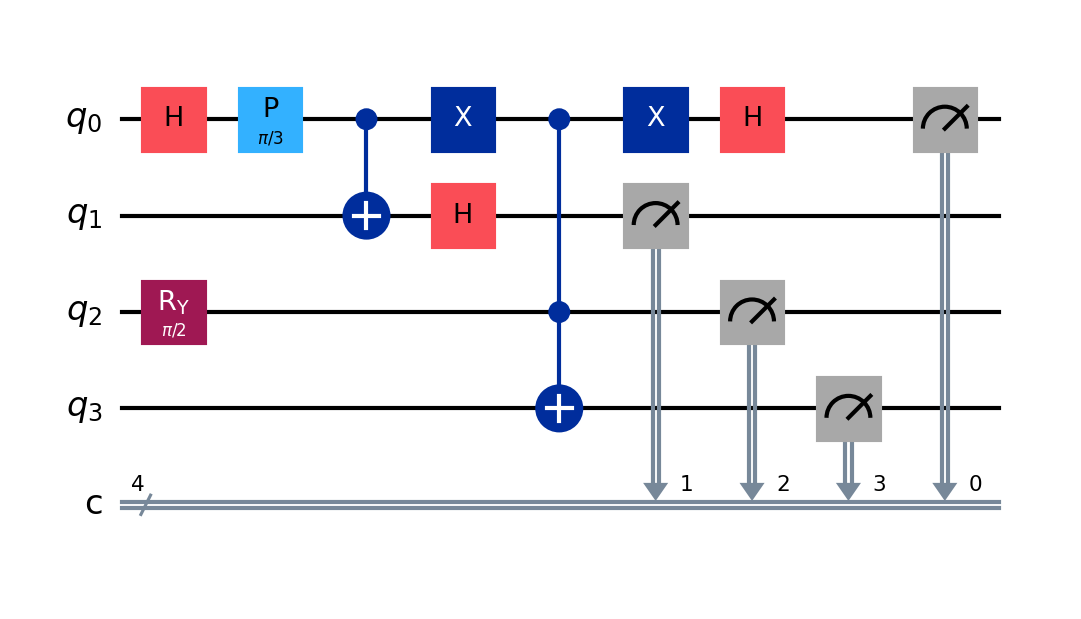}
    \caption{(Color online) Quantum circuit representation of the delayed-choice quantum eraser with a quantum obstacle.}
     \label{fig:quantum_circuit}
 \end{figure}

The optical setup explained above can be simulated by an equivalent quantum circuit shown by Fig. \ref{fig:quantum_circuit} that can be implemented on cloud-based quantum computers. The qubits $q_0$ and $q_1$ are used to simulate the signal and idler photons respectively. The qubit $q_2$ is used to simulate the action of the quantum obstacle while the qubit $q_3$ is used to count the number of events when the signal photon is absorbed by the quantum obstacle and does not reach the detectors $D_1$ or $D_2$. In the optical experiment, the entangled signal-idler photon pair is generated first by the SPDC process, after which the signal photon propagates through the Mach–Zehnder interferometer. In the quantum circuit implementation, however, the Bell state is made using the Hadamard gate first, followed by a CNOT gate, which is simply a convenient way to prepare the same entangled state. In the circuit model, the signal is prepared in a superposition of two paths by application of Hadamard gate. Then, signal qubit and idler qubit get entangled by application of CNOT gate. A relative phase shift $\phi$ is introduced between the signal and idler qubit by application of phase gate. The rotation gate (parameterized by an angle $\theta_b$) is applied on obstacle qubit, which allows a continuous transition between complete absence and complete presence of an obstacle. Here, the absorption marker qubit plays its role whenever the signal photon propagates through path 1 and encounters the obstacle then the absorption marker qubit flips its state and records the interaction event.  After post-selecting the no-absorption events, the remaining sub-ensemble (when only some specific type of data is considered) exhibits partial coherence. Depending on the measurement basis chosen for the idler qubit, interference either appears or disappears.  Consequently, the present model provides a unified framework to investigate delayed-choice quantum erasure, interaction-free measurement, and complementarity relations within a four-qubit quantum circuit.

\section{Mathematical analysis of complementarity relations} \label{sec:mathematical}

We have already specified that the qubits $q_0$, $q_1$ and  $q_2$ are used to represent the states of signal photon, idler photon, quantum obstacle, respectively while the qubit $q_3$ is used to record the cases when signal photon is absorbed by the quantum obstacle. Henceforth, we will be using the subscripts `s', `i', `b' and `a' for the qubits  $q_0$, $q_1$,  $q_2$ and $q_3$, respectively. The states $|0\rangle_s$ and $|1\rangle_s$ of the signal photon respectively represent the `upper' and `lower' path of the Mach–Zehnder interferometer taken by the signal photon. The state of quantum obstacle can be represented by $\alpha|0\rangle_b + \beta|1\rangle_b$ with $ |0\rangle_b$ and $ |1\rangle_b $ respectively denoting the absence and presence of the quantum obstacle with $\alpha=\cos\frac{\theta_b}{2}$  and $\beta=\sin\frac{\theta_b}{2}$ controlling the amount of superposition. The initial state of the four qubits can be written as 
\begin{equation}
|\Psi_0\rangle =|0\rangle_s
|0\rangle_i
\left(\alpha |0\rangle_b + \beta |1\rangle_b\right)
|0\rangle_a .
\label{eq:psi1}
\end{equation}
The action of Hadamard gate on signal qubit is equivalent to creation of two spatial path and thus the state can be written as 
\begin{equation}
|\Psi_1\rangle
=
\frac{|0\rangle_s+|1\rangle_s}{\sqrt{2}}
|0\rangle_i
\left(\alpha |0\rangle_b+\beta |1\rangle_b\right)
|0\rangle_a .\qquad
\label{eq:hadamard-bs}
\end{equation}
The action of entangling the signal and idler is implemented via the operation of CNOT gate with signal as control qubit and idler as the target qubit. Thus, the evolved state can be written as 
\begin{equation}
|\Psi_2\rangle = \frac{|0\rangle_s|0\rangle_i+|1\rangle_s|1\rangle_i}{\sqrt{2}}\left(\alpha |0\rangle_b+\beta |1\rangle_b\right)|0\rangle_a .
\label{eq:entanglemnt}
\end{equation}
After the application of phase gate on the signal qubit, the state can be written as
\begin{equation}
|\Psi_3\rangle
=
\frac{
|0\rangle_s|0\rangle_i
+
e^{i\phi}|1\rangle_s|1\rangle_i
}{\sqrt{2}}
\left(\alpha |0\rangle_b+\beta |1\rangle_b\right)
|0\rangle_a .
\label{eq:phase}
\end{equation}
Since the absorption of photon only occurs if the signal photon is in state $|0\rangle_s$ and quantum obstacle is in state $|1\rangle_b$, so the flipping of the absorption qubit can be represented as
\[
|0\rangle_s|1\rangle_b|0\rangle_a
\rightarrow
|0\rangle_s|1\rangle_b|1\rangle_a .
\]
So, the evolved state can be written as
\begin{equation}
|\Psi_4\rangle
=
\frac{\alpha}{\sqrt{2}}
|0\rangle_s|0\rangle_i|0\rangle_b|0\rangle_a
+
\frac{\beta}{\sqrt{2}}
|0\rangle_s|0\rangle_i|1\rangle_b|1\rangle_a
+
\frac{\alpha e^{i\phi}}{\sqrt{2}}
|1\rangle_s|1\rangle_i|0\rangle_b|0\rangle_a
+
\frac{\beta e^{i\phi}}{\sqrt{2}}
|1\rangle_s|1\rangle_i|1\rangle_b|0\rangle_a .
\label{eq:absobtion}
\end{equation}
The absorption event only corresponds to the marker state \(|1\rangle_a\). So, only one term contributes here 
and thus absorption probability of the photon is  
\[
P_{\mathrm{abs}}
=
\left|\frac{\beta}{\sqrt{2}}\right|^2.
\]
Using \(\beta=\sin(\theta_b/2)\) , we get
\begin{equation}P_{\mathrm{abs}}
=
\frac{1}{2}\sin^2\frac{\theta_b}{2}
.
\label{eq:probofabsorption}
\end{equation}
 \begin{figure}[htbp]
 \centering
 \includegraphics[width=0.60\linewidth]{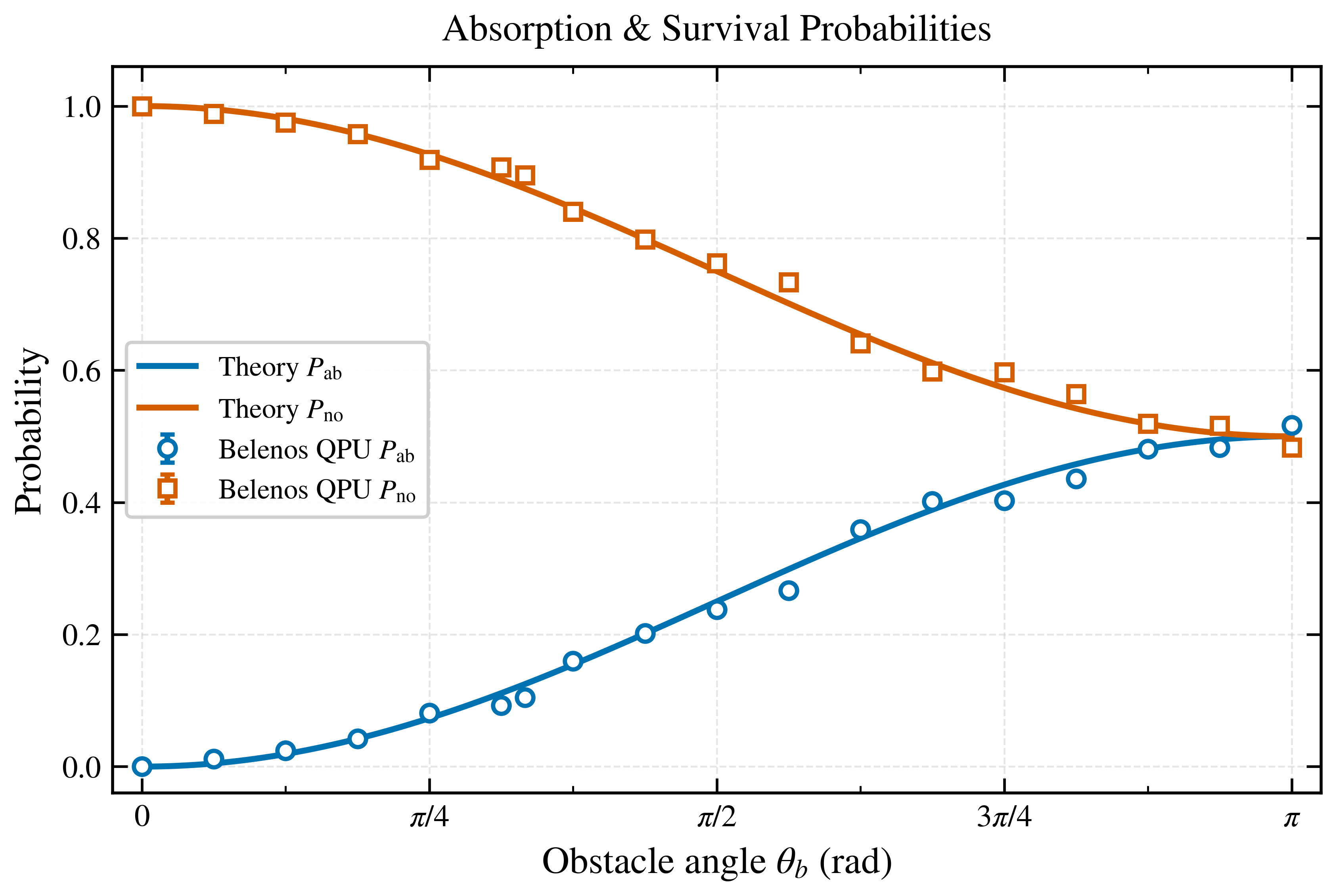}
 \hfill
 \caption{
 Absorption and no-absorption probabilities  as functions of the obstacle angle
 $\theta_b$ obtained from the photonic quantum computer (Balenos) provided by Quandela. As the obstacle state evolves from
 $|0\rangle_b$ (absent) to $|1\rangle_b$ (present),
 the probability of absorption increases while the probability
 of obtaining a no-absorption event decreases.
 }
 \label{Fig:abs_prob}
 \end{figure}
Further, the non-normalized state of signal, idler and quantum obstacle state in the case of no absorption event can be written as   
\begin{equation}
|\Psi_{\mathrm{no}}\rangle_{\mathrm{unnorm}}
=
\frac{\alpha}{\sqrt{2}}
|0\rangle_s|0\rangle_i|0\rangle_b
+
\frac{\alpha e^{i\phi}}{\sqrt{2}}
|1\rangle_s|1\rangle_i|0\rangle_b
+
\frac{\beta e^{i\phi}}{\sqrt{2}}
|1\rangle_s|1\rangle_i|1\rangle_b .
\label{eq:no-absorbtionbrach}
\end{equation}
Its normalized value gives the probability of no absorption of photon as :
\[
P_{\mathrm{no}}
=
\frac{\alpha^2}{2}
+
\frac{\alpha^2}{2}
+
\frac{\beta^2}{2}
=
\alpha^2+\frac{\beta^2}{2}.
\]
Since \(\alpha^2+\beta^2=1\),
\begin{equation}
P_{\mathrm{no}}
=
1-\frac{1}{2}\sin^2\frac{\theta_b}{2}
.
\label{eq:probofnoabsobtion}
\end{equation}
Fig. \ref{Fig:abs_prob} shows the variation of absorption probability of photon with obstacle angle and we can see that the absorption probability reaches a maximum value of $\frac{1}{2}$ for $\theta_b=\pi$.

\subsection{Which-way information not carried by idler}

In the circuit the idler states $|0\rangle_i$ and $|1\rangle_i$ are orthogonal,
$\langle 0|1\rangle_i=0$, so the idler carries full which-way information.
Measuring the idler in the eraser basis $|\pm\rangle_i=(|0\rangle_i\pm|1\rangle_i)/\sqrt{2}$
and conditioning on the outcome removes this information from the conditional
signal--obstacle state: since $\langle\pm|0\rangle_i=1/\sqrt2$ and
$\langle\pm|1\rangle_i=\pm1/\sqrt2$, the two idler branches enter with equal
modulus and differ at most by a sign. The conditioned data therefore behave as
if the idler states had effective overlap $\gamma_{\rm eff}=\pm1$ for the
outcome $|\pm\rangle_i$. For the outcome $|+\rangle_i$ the unnormalized
no-absorption state is, up to a constant factor,
\begin{equation}
|\psi_{\mathrm{no}}\rangle_{\mathrm{unnorm}}
=
\frac{1}{\sqrt{2}}
\left[
\alpha |0\rangle_s|0\rangle_b
+
\alpha e^{i\phi}|1\rangle_s|0\rangle_b
+
\beta e^{i\phi}|1\rangle_s|1\rangle_b
\right].
\label{eq:interectionffree}
\end{equation}
After the use of second beam splitter in the optical circuit and the use of Hadamard gate in the quantum circuit, two signal paths recombine again 
\[
|0\rangle_s \rightarrow \frac{|D_1\rangle+|D_2\rangle}{\sqrt{2}},
\qquad
|1\rangle_s \rightarrow \frac{|D_1\rangle-|D_2\rangle}{\sqrt{2}}.
\]
Here,  \(D_1\) is bright detector  and \(D_2\) is the dark detector.
So, the output state can be written as 
\begin{equation}
|\psi_{\mathrm{out}}\rangle
=
\frac{\alpha}{2}
(1+e^{i\phi})|D_1\rangle|0\rangle_b
+
\frac{\alpha}{2}
(1-e^{i\phi})|D_2\rangle|0\rangle_b
+
\frac{\beta e^{i\phi}}{2}
|D_1\rangle|1\rangle_b
-
\frac{\beta e^{i\phi}}{2}
|D_2\rangle|1\rangle_b .
\label{eq:secondbeamsplitter}
\end{equation}
 \begin{figure}[htbp]
     \centering
     \includegraphics[width=0.95\columnwidth]{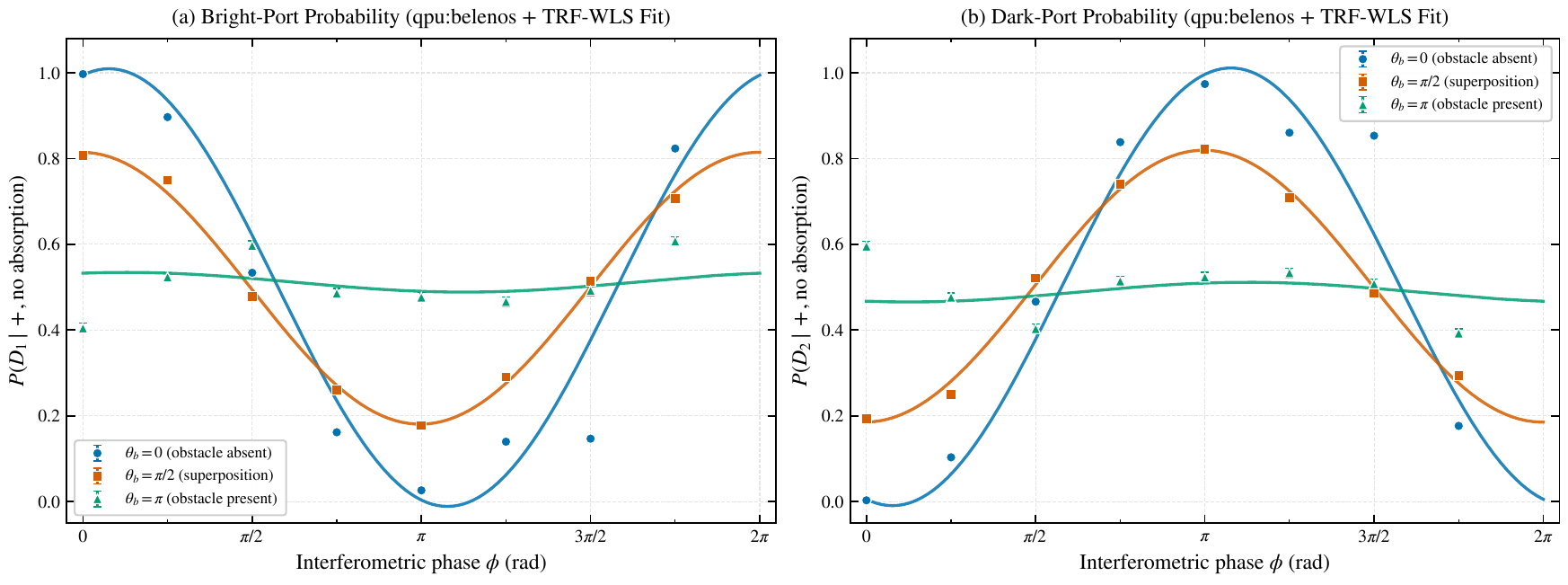}   
     \caption{
     (Color online) Conditional bright-port and dark-port probabilities as functions of
     the interferometric phase $\phi$ for three representative obstacle
     settings, $\theta_b=0$, $\theta_b=\pi/2$, and $\theta_b=\pi$ obtained from the photonic quantum computer (Balenos) provided by Quandela.
     The left panel shows the bright-port probability
     $P(D_1|+,\mathrm{no\ absorption})$, while the right panel shows the
     dark-port probability
     $P(D_2|+,\mathrm{no\ absorption})$. For an absent obstacle
     ($\theta_b=0$), the detector probabilities exhibit high-contrast
     complementary interference fringes. At the intermediate obstacle
     setting ($\theta_b=\pi/2$), the oscillation amplitude decreases due
     to partial loss of coherence. When the obstacle is fully present
     ($\theta_b=\pi$), both probabilities become nearly phase
     independent, indicating strong suppression of interference. The two
     detector probabilities remain complementary and satisfy
     $P(D_1)+P(D_2)\approx1$ throughout the phase scan.
     }
     \label{fig:bright_dark_ports}
 \end{figure}
 \begin{figure}[htbp]
 \centering
 \includegraphics[width=0.60\linewidth]{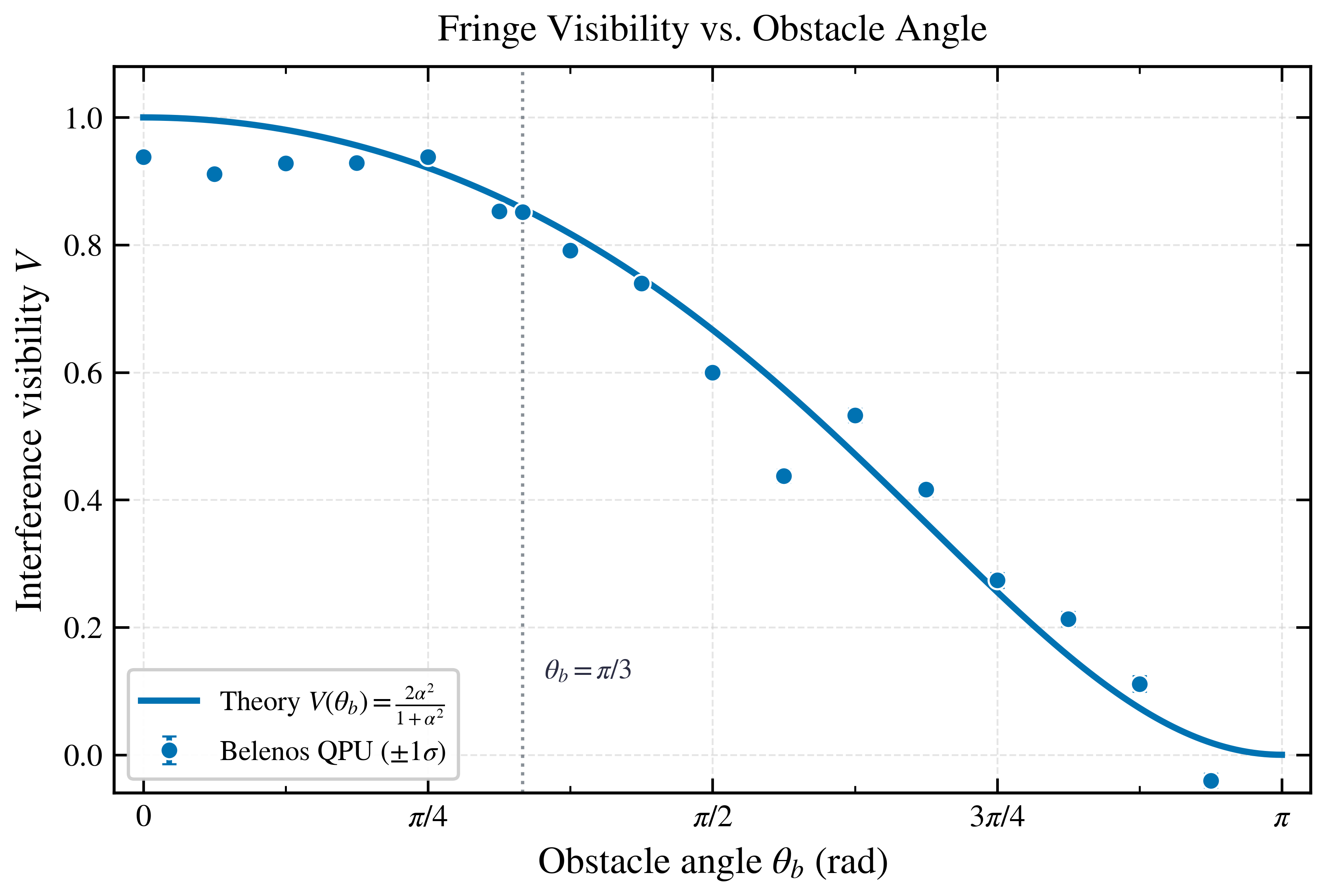}
 \caption{
 (Color online) Visibility as a function of the obstacle angle $\theta_b$. The solid curve shows the analytical prediction, while the circular markers represent results obtained from the photonic quantum computer (Balenos) provided by Quandela. The visibility decreases continuously from unity at $\theta_b=0$ to nearly zero at $\theta_b=\pi$, indicating the progressive suppression of interference due to the increasing presence of the quantum obstacle. The close agreement between theory and simulation confirms that the obstacle gradually transfers coherence into which-way information, thereby reducing the interference contrast.
 }
 \label{fig:visibility}
 \end{figure}
The probability of a bright detector click can be written as 
\begin{equation}
P(D_1)
=
\cos^2\frac{\theta_b}{2}
\cos^2\frac{\phi}{2}
+
\frac{1}{4}\sin^2\frac{\theta_b}{2}.
\label{eq:prbD1}
\end{equation}
Similarly, probability for the dark detector can be written as 
\begin{equation}
P(D_2)
=
\cos^2\frac{\theta_b}{2}
\sin^2\frac{\phi}{2}
+
\frac{1}{4}\sin^2\frac{\theta_b}{2}.
\label{eq:prbD2}
\end{equation}
From Eqns. (\ref{eq:probofabsorption}), (\ref{eq:prbD1}) and (\ref{eq:prbD2}), we can clearly see that
\begin{equation}
  P(D_1)+P(D_2)+P_{\mathrm{abs}}=1.  
\end{equation}
For a completely absent obstacle i.e., $\theta_b=0$, $P(D_1)=\cos^2\frac{\phi}{2}$ and $P(D_2)=\sin^2\frac{\phi}{2}$ which means that the detector probabilities change with phase, thus showing full interference.
For obstacle in equal superposition, \(\theta_b=\pi/2\), $P_{\mathrm{abs}}=\frac{1}{4}$, $P(D_1)=\frac{1}{2}\cos^2\frac{\phi}{2} + \frac{1}{8}$ and $P(D_2)=
\frac{1}{2}\sin^2\frac{\phi}{2} + \frac{1}{8}$, the interference is partially reduced.  For a fully present obstacle or a fully absorbent obstacle, \(\theta_b=\pi\) , $P_{\mathrm{abs}}=\frac{1}{2}$,  $P(D_1)=\frac{1}{4}$ and $P(D_2)=\frac{1}{4}$. Both detector probabilities become independent of \(\phi\). Therefore, the interference disappears. Fig. \ref{fig:bright_dark_ports} shown the variation of the both bright and dark detector ports with obstacle angle for the scenario when idler erases the which-way information. Further, the visibility in the setup can be written as 
\begin{equation}
  V=\frac{2|\alpha|^2|\gamma|}
{2|\alpha|^2+|\beta|^2}
=
\frac{
2\cos^2(\theta_b/2)
}
{
1+\cos^2(\theta_b/2)
}.
\label{eq:vissibility}
\end{equation}
Fig. \ref{fig:visibility} plots the variation of visibility with obstacle angle.

\subsection{Loss of coherence if which-way information is carried by idler photon or quantum obstacle}

The normalized joint state of signal photon, idler photon and quantum obstacle for the case of no-absorption event (\ref{eq:no-absorbtionbrach}) can be written as 
\begin{equation}
|\Psi_{\mathrm{no}}\rangle
= \frac{2}{2|\alpha|^2 + |\beta|^2} \{
\frac{\alpha}{\sqrt{2}}
|0\rangle_s|0\rangle_i|0\rangle_b
+
\frac{\alpha e^{i\phi}}{\sqrt{2}}
|1\rangle_s|1\rangle_i|0\rangle_b
+
\frac{\beta e^{i\phi}}{\sqrt{2}}
|1\rangle_s|1\rangle_i|1\rangle_b \}.
\label{eq:no-absorbtionbrach2}
\end{equation}
Let us now trace out the idler state and find the reduced density matrix for
the situation in which the idler states are not orthogonal, i.e.,
$\langle 0|1\rangle_i=\gamma$. Here $\gamma$ is the physical overlap of the idler
states: $\gamma=0$ (orthogonal states, as in our circuit) means full which-way
information in the idler, and $|\gamma|=1$ means none. Intermediate values
describe imperfect which-way marking. Measuring the idler in the computational
basis leaves $\gamma$ unchanged, whereas conditioning on an eraser-basis
outcome acts as $\gamma_{\rm eff}=\pm1$. The reduced density matrix
can be written as
\begin{equation}
 \rho_{sb}= \frac{1}{2|\alpha|^2 + |\beta|^2}
\begin{pmatrix}
|\alpha|^2 & 0 &
\gamma^*|\alpha|^2 e^{-i\phi} &
\gamma^*\alpha\beta^* e^{-i\phi} \\

0 & 0 & 0 & 0 \\

\gamma|\alpha|^2 e^{i\phi} & 0 &
|\alpha|^2 & \alpha\beta^* \\

\gamma\alpha^*\beta e^{i\phi} & 0 &
\alpha^*\beta & |\beta|^2
\end{pmatrix}.
\end{equation}
We can clearly see that for $\gamma=0$ all coherence terms connecting
$|00\rangle_{sb}$ with the other basis states disappear, and for $|\gamma|=1$
all the coherence terms are retained. So, for $\gamma=0$ no interference will
be observed by the detectors for the signal photons. Let us now consider the situation in which the idler is measured in the eraser
basis, $|\pm\rangle_i=(|0\rangle_i\pm|1\rangle_i)/\sqrt{2}$, and the data are
conditioned on the outcome. The effective overlap is then
$|\gamma_{\rm eff}|=1$ (the which-way information carried by the idler is
erased). We can see the emergence of coherence, and hence interference in the
signal photons, but the amount of interference also depends on the parameters
of the quantum obstacle. If we trace out the state of quantum obstacle, then the state of signal qubit can be written as
\begin{equation}
\rho_s^{\mathrm{norm}} =
\frac{1}{2|\alpha|^2+|\beta|^2}
\begin{pmatrix}
|\alpha|^2 &
\gamma^*|\alpha|^2 e^{-i\phi} \\

\gamma|\alpha|^2 e^{i\phi} &
|\alpha|^2+|\beta|^2
\end{pmatrix}.
\end{equation}
 
If instead of tracing the idler qubit, if we trace out the quantum obstacle qubit, then the joint state of signal and idler photon under the condition that idler states are partially overlapping can be written as 
\begin{equation}
\rho_{si}=\frac{1}{2|\alpha|^2+|\beta|^2}
\begin{pmatrix}
|\alpha|^2 & 0 &
|\alpha|^2\gamma^*e^{-i\phi} &
|\alpha|^2\sqrt{1-|\gamma|^2}e^{-i\phi}\\
0 & 0 & 0 & 0\\
|\alpha|^2\gamma e^{i\phi} & 0 &
(|\alpha|^2+|\beta|^2)|\gamma|^2 &
(|\alpha|^2+|\beta|^2)\gamma\sqrt{1-|\gamma|^2}\\
|\alpha|^2\sqrt{1-|\gamma|^2}e^{i\phi} & 0 &
(|\alpha|^2+|\beta|^2)\gamma^*\sqrt{1-|\gamma|^2} &
(|\alpha|^2+|\beta|^2)(1-|\gamma|^2)
\end{pmatrix}.
\end{equation}
Let us now consider some limiting cases.
\subsubsection{Case 1: Quantum obstacle is not present ($\alpha=1$ and $\beta=0$)}
\begin{equation}
\rho_{si}=\frac{1}{2}
\begin{pmatrix}
1 & 0 &
\gamma^*e^{-i\phi} &
\sqrt{1-|\gamma|^2}e^{-i\phi}\\
0 & 0 & 0 & 0\\
\gamma e^{i\phi} & 0 &
|\gamma|^2 &
\gamma\sqrt{1-|\gamma|^2}\\
\sqrt{1-|\gamma|^2}e^{i\phi} & 0 &
\gamma^*\sqrt{1-|\gamma|^2} &
1-|\gamma|^2
\end{pmatrix}.
\end{equation}
For the case that idler states are identical $\gamma=1$, the joint state of signal and idler can be written as
\begin{equation}
\rho_{si}=
\frac{1}{2}
\begin{pmatrix}
1 & 0 & e^{-i\phi} & 0\\
0 & 0 & 0 & 0\\
e^{i\phi} & 0 & 1 & 0\\
0 & 0 & 0 & 0
\end{pmatrix}.
\end{equation}
which basically means that the joint state of signal and idler is separable state as $|\psi\rangle_{si}= \frac{|0\rangle_s+e^{i\phi}|1\rangle_s}{\sqrt2} \otimes  0\rangle_i$.

For the case that idler states are orthogonal $\gamma=0$, the joint state of signal and idler can be written as
\begin{equation}
\rho_{si}=
\frac{1}{2}
\begin{pmatrix}
1 & 0 & 0 & e^{-i\phi}\\
0 & 0 & 0 & 0\\
0 & 0 & 0 & 0\\
e^{i\phi} & 0 & 0 & 1
\end{pmatrix}.
\end{equation}
which basically means that signal state and idler state are maximally entangled.

\subsubsection{Case 2: Quantum obstacle is fully present ($\alpha=0$ and $\beta=1$)}
\begin{equation}
\rho_{si}=
\begin{pmatrix}
0 & 0 & 0 & 0\\
0 & 0 & 0 & 0\\
0 & 0 & |\gamma|^2 &
\gamma\sqrt{1-|\gamma|^2}\\
0 & 0 & \gamma^*\sqrt{1-|\gamma|^2} &
1-|\gamma|^2
\end{pmatrix}.
\end{equation}
We can see that the signal-idler state is a pure product state. The signal is always in \(|1\rangle_s\) and only the idler state changes with \(\gamma\).

\subsection{Relationship between visibility and distinguishability }
Let us now explore the relationship between wave-like and particle-like characteristics in the system under consideration. The wave-like properties can be quantified by calculating the visibility for the signal output. The visibility for the signal can be written as
\begin{equation}
    V=\frac{2|\alpha|^2|\gamma|}
{2|\alpha|^2+|\beta|^2}
\label{eq:visibilty_final}
\end{equation}
The two apriori probabilities of the signal alternatives are $ p_0=\frac{|\alpha|^2}{2|\alpha|^2+|\beta|^2} $ and $p_1=\frac{|\alpha|^2+|\beta|^2}
{2|\alpha|^2+|\beta|^2}$ and the overlap between the corresponding marker states is $ s=|\langle M_0|M_1\rangle| =\frac{|\alpha||\gamma|}{\sqrt{|\alpha|^2+|\beta|^2}}.$ Therefore, visibility (\ref{eq:visibilty_final}) can also be expressed as $V=2\sqrt{p_0p_1}\,s$.

For quantifying the particle-like properties, we will use unambiguous quantum state discrimination (UQSD) \cite{Helstrom1976,Ivanovic1987,bera2015duality}. 
For two pure marker states with unequal prior probabilities, the optimal UQSD inconclusive probability is
\begin{equation}
   Q_{\min}=
\begin{cases}
2\sqrt{p_0p_1}\,s,
&
s\leq\sqrt{\dfrac{p_{\min}}{p_{\max}}},\\[8pt]
p_{\min}+p_{\max}s^2,
&
s>\sqrt{\dfrac{p_{\min}}{p_{\max}}}.
\end{cases} \label{eq:Qmin}
\end{equation}
Here, $
p_{\min}=\min(p_0,p_1)$ and $ p_{\max}=\max(p_0,p_1)$ and the UQSD distinguishability is $ D_{\mathrm{Q}}=1-Q_{\min}$. The relationship between visibility and distinguishability in case of quantum interference experiment was given by Englert as $ V^2+D^2\leq 1$. We will now prove the inequality in both cases.

\subsubsection{Case 1: $s\leq\sqrt{\frac{p_{\min}}{p_{\max}}}$}

Since
\[
Q_{\min}=2\sqrt{p_0p_1}s=V,
\]
we have
\[
D_{\mathrm{Q}}=1-V.
\]
Consequently,
\[
\begin{aligned}
V^2+D_{\mathrm{Q}}^2
&=V^2+(1-V)^2\\
&=1-2V(1-V).
\end{aligned}
\]
Since \(0\leq V\leq1\),
\[
V^2+D_{\mathrm{Q}}^2\leq1.
\]

\subsubsection{Case 2: $s>\sqrt{\frac{p_{\min}}{p_{\max}}}$}
For simplicity, let $ p=p_{\min}, q=p_{\max} $,  where $p+q=1$ and $p\leq q$. The UQSD inconclusive probability is $ Q_{\min}=p+qs^2 $ and the visibility is $V=2\sqrt{pq}\,s$. Therefore,
\begin{equation}
    \begin{aligned}
V^2+D_{\mathrm{Q}}^2
&=4pqs^2+q^2(1-s^2)^2\\
&=q\left[4ps^2+q(1-s^2)^2\right].
\end{aligned}
\end{equation}
Let us set \(x=s^2\). Then $F(x)=4pqx+q^2(1-x)^2$. This is a convex quadratic function of \(x\). In this case, $\frac{p}{q}<x\leq1$. A convex function on an interval cannot exceed the larger of its endpoint values. At the endpoints, 
\[
F(1)=4pq\leq1,
\]
and
\[
\begin{aligned}
F\left(\frac pq\right)
&=4p^2+(q-p)^2\\
&=1-4p(1-2p)\\
&\leq1,
\end{aligned}
\]
Since \(0\leq p\leq1/2\). We can clearly see that
$$
V^2+D_{\mathrm{Q}}^2\leq1.
$$

 \begin{figure}[htbp]
     \centering
     \includegraphics[width=0.8\linewidth]{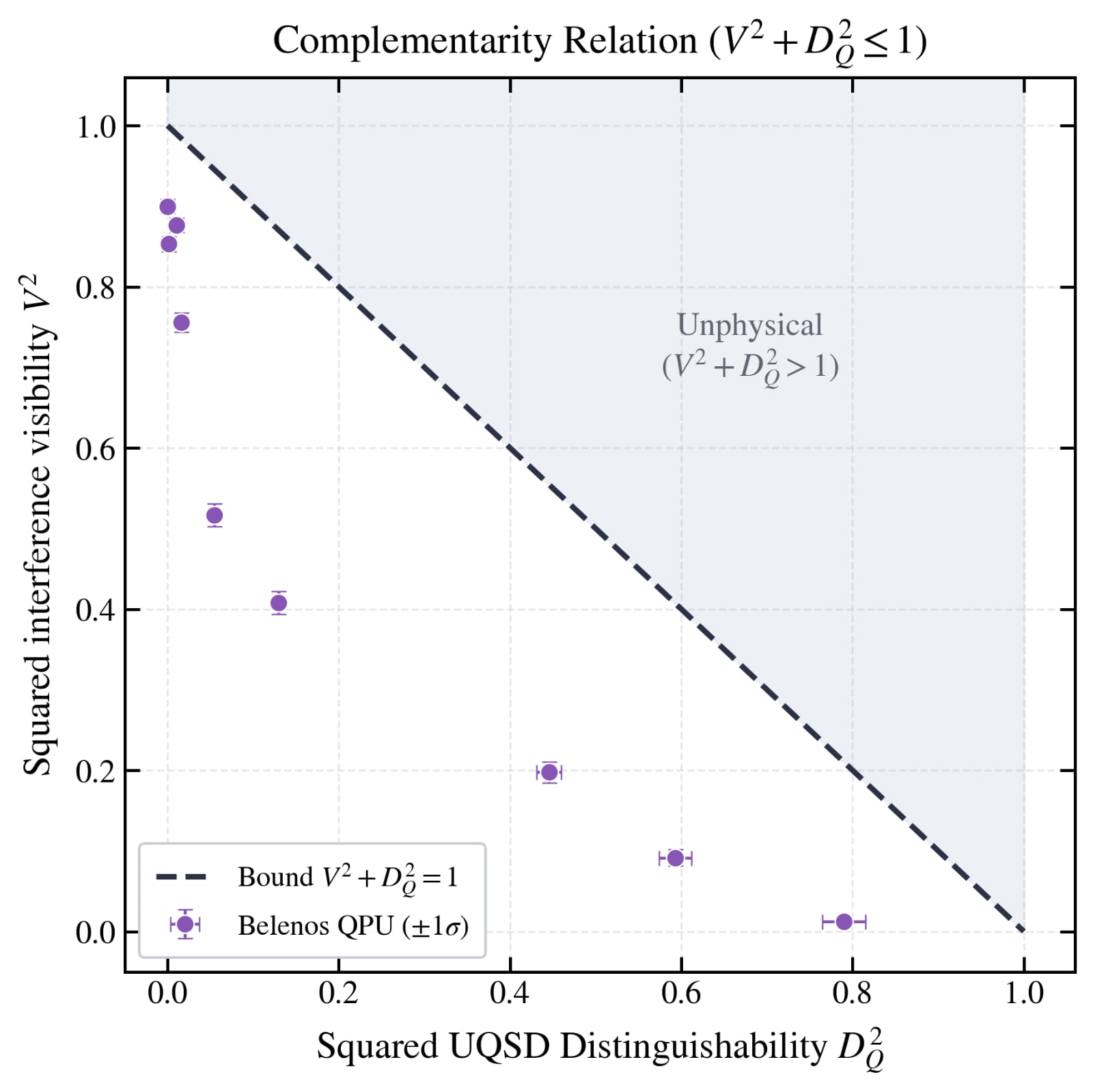}
     \caption{ (Color online) This graph shows the complementarity relation between the  interference visibility $V$ and UQSD distinguishability $D_Q$ obtained from the photonic quantum computer (Balenos) provided by Quandela. Each point corresponds to a different value of the obstacle angle  $\theta_b$. when the obstacle related path information is small, $D_Q \approx 0$, the interference visibility remains close to unity. As the obstacle gradually becomes present, the path - conditioned obstacle states become more distinguishable, causing $D_Q$ to increase and $V$ to decrease.} 
     \label{fig:Vsim_DQ}
 \end{figure}
This work concludes that increasing the availability of which-way information reduces the visibility of the interference pattern. Complete path indistinguishability $(D_Q=0)$, allows maximal visibility, whereas complete which-way information $(D_Q=1)$,  removes the interference completely. For the UQSD measure, equality $V^2+D_Q^2=1$ is reached only at the end points
$(V,D_Q)=(1,0)$ (for balanced paths) and $(0,1)$; for intermediate overlaps
the inequality is strict. The relation is saturated for all $s$ by the
minimum-error (Helstrom) distinguishability
$D_H=\|p_0\rho_0-p_1\rho_1\|_1=\sqrt{1-V^2}$ of pure marker states, which is a
different quantity from $D_Q$. In the model under consideration, the which-way information can come from the idler states as well as the states of quantum obstacle. Fig. \ref{fig:Vsim_DQ} shows the complementary relation between visibility and distinguishability as obtained in our model.  We can see that increasing $\theta_b$ enhances the obstacle-present component, allowing the obstacle and absorption marker to retain more information about the path taken by the particle. Consequently, the interference visibility ($V$) decreases, whereas the path distinguishability ($D_Q$) increases.

\section{Triality relations in delayed-choice quantum erasure experiment} \label{sec:triality_relations}

In a two-path interferometer coupled to an auxiliary system, the wave--particle
duality relation generalizes to a triality relation among three complementary
quantities: the path predictability $P$, the interference visibility $V$, and
the entanglement (concurrence) $C$ between the signal and its partner system
\cite{jakob2010quantitative,qureshi2021predictability,roy2022coherence}. For a pure two-qubit state of the form
\begin{equation}
|\Psi\rangle_{si} = c_0\,|0\rangle_s|0\rangle_i + c_1 e^{i\phi}\,|1\rangle_s|1\rangle_i,
\qquad \langle 0|1\rangle_i = \gamma,
\label{eq:state}
\end{equation}
with $|c_0|^2+|c_1|^2=1$, the reduced signal state is
\begin{equation}
\rho_s=\mathrm{Tr}_i|\Psi\rangle\langle\Psi|
=\begin{pmatrix}
|c_0|^2 & c_0c_1^{*}\gamma^{*}e^{-i\phi}\\[2pt]
c_0^{*}c_1\gamma\, e^{i\phi} & |c_1|^2
\end{pmatrix}.
\label{eq:rhos}
\end{equation}
The three quantities are defined as
\begin{align}
P &= \bigl|\rho_{00}-\rho_{11}\bigr| = \bigl|\,|c_0|^2-|c_1|^2\,\bigr|, \label{eq:P}\\
V &= 2|\rho_{01}| = 2|c_0c_1|\,|\gamma|, \label{eq:V}\\
C &= 2\sqrt{\det\rho_s} = 2|c_0c_1|\sqrt{1-|\gamma|^2}, \label{eq:C}
\end{align}
and satisfy
\begin{equation}
P^2+V^2+C^2=\bigl(|c_0|^2-|c_1|^2\bigr)^2+4|c_0c_1|^2\bigl[|\gamma|^2+(1-|\gamma|^2)\bigr]=1.
\label{eq:triality}
\end{equation}
Here $\gamma=0$ corresponds to orthogonal idler states (complete which-way
information) and $|\gamma|=1$ to identical idler states (no which-way
information). In the circuit of Fig.~2 the idler states are orthogonal, so
$\gamma=0$, and the interferometer is balanced, so $c_0=c_1=1/\sqrt{2}$.

\subsection{Ensemble description}
For $\gamma=0$, Eq.~\eqref{eq:rhos} gives
\begin{equation}
\rho_s=\tfrac12\bigl(|0\rangle\langle 0|+|1\rangle\langle 1|\bigr),
\end{equation}
so the off-diagonal terms vanish and
\begin{equation}
P_{\rm ens}=0,\qquad V_{\rm ens}=0,\qquad C_{\rm ens}=1 .
\end{equation}
Thus no interference is observed when the idler outcomes are not sorted, and
$P_{\rm ens}^2+V_{\rm ens}^2+C_{\rm ens}^2=1$ is saturated by the
signal--idler entanglement.

\subsection{Sub-ensemble description}
Consider now measuring the idler in the eraser basis
$|\pm\rangle_i=(|0\rangle_i\pm|1\rangle_i)/\sqrt{2}$. The state
\eqref{eq:state} with $\gamma=0$ can be rewritten as
\begin{equation}
|\Psi\rangle_{si}=\frac{1}{\sqrt{2}}\Bigl[\bigl(c_0|0\rangle_s+c_1e^{i\phi}|1\rangle_s\bigr)|+\rangle_i
+\bigl(c_0|0\rangle_s-c_1e^{i\phi}|1\rangle_s\bigr)|-\rangle_i\Bigr].
\label{eq:eraser}
\end{equation}
Each idler outcome occurs with probability $1/2$, and the conditional signal
states are the pure states
\begin{equation}
|\psi_\pm\rangle_s=c_0|0\rangle_s\pm c_1e^{i\phi}|1\rangle_s .
\end{equation}
Being pure product states, they have $\det\rho_s=0$ and hence $C_\pm=0$, while
\begin{equation}
P_\pm=\bigl|\,|c_0|^2-|c_1|^2\,\bigr|,\qquad V_\pm=2|c_0c_1|,\qquad C_\pm=0,
\end{equation}
so that $P_\pm^2+V_\pm^2+C_\pm^2=1$. For the balanced case, $P_\pm=0$ and
$V_\pm=1$. After the final beam splitter,
$|0\rangle_s\to(|D_1\rangle+|D_2\rangle)/\sqrt2$ and
$|1\rangle_s\to(|D_1\rangle-|D_2\rangle)/\sqrt2$, and the conditional detection
probabilities are
\begin{align}
P(D_1|\pm)&=\tfrac12\bigl|c_0\pm c_1e^{i\phi}\bigr|^2=\tfrac12\pm|c_0c_1|\cos(\phi+\phi_0),\\
P(D_2|\pm)&=\tfrac12\bigl|c_0\mp c_1e^{i\phi}\bigr|^2=\tfrac12\mp|c_0c_1|\cos(\phi+\phi_0),
\end{align}
with $\phi_0=\arg(c_1/c_0)$. The fringe contrast
$(P_{\max}-P_{\min})/(P_{\max}+P_{\min})=2|c_0c_1|$ reproduces $V_\pm$. In the
balanced case, $P(D_1|+)=\cos^2(\phi/2)$ and $P(D_1|-)=\sin^2(\phi/2)$, so each
sub-ensemble shows full visibility, and the two fringes are shifted by $\pi$
(a fringe and an anti-fringe).

\subsection{Average ensemble}
Weighting the two sub-ensembles by $P(+)=P(-)=1/2$,
\begin{equation}
P_{\rm avg}(D_1)=\tfrac12P(D_1|+)+\tfrac12P(D_1|-)=\tfrac12,\qquad
P_{\rm avg}(D_2)=\tfrac12 ,
\end{equation}
because the $\cos(\phi+\phi_0)$ terms cancel. Equivalently,
\begin{equation}
\rho_{\rm avg}=\tfrac12|\psi_+\rangle\langle\psi_+|+\tfrac12|\psi_-\rangle\langle\psi_-|
=\begin{pmatrix}|c_0|^2&0\\0&|c_1|^2\end{pmatrix}=\rho_s\big|_{\gamma=0},
\end{equation}
which is the unsorted ensemble of Sec.~4.1, with $V_{\rm avg}=0$. Interference
is therefore not recovered in the unsorted data; it appears only after the
signal detections are sorted according to the idler outcomes.

\subsection{Triality in ensemble and sub-ensemble}
For the balanced case, the three descriptions give
\begin{center}
\begin{tabular}{lcccc}
\hline
Description & $P$ & $V$ & $C$ & $P^2+V^2+C^2$\\
\hline
Full ensemble ($\gamma=0$) & 0 & 0 & 1 & 1\\
Sub-ensemble $|\pm\rangle_i$ & 0 & 1 & 0 & 1\\
Average ensemble & 0 & 0 & 1 & 1\\
\hline
\end{tabular}
\end{center}
Note that $V_{\rm avg}\neq\tfrac12(V_++V_-)$: the triality relation holds for a
pure joint state or a pure conditional state and is not linear under averaging.
The average ensemble is the mixed state $\rho_{\rm avg}=\rho_s$, whose
quantities are those of Sec.~4.1. The quantum eraser therefore does not restore
interference in the full ensemble; it reveals the interference encoded in the
signal--idler correlations.

\subsection{Triality in the presence of the quantum obstacle}
\begin{figure}[t]
 \centering
 \includegraphics[width=0.85\linewidth]{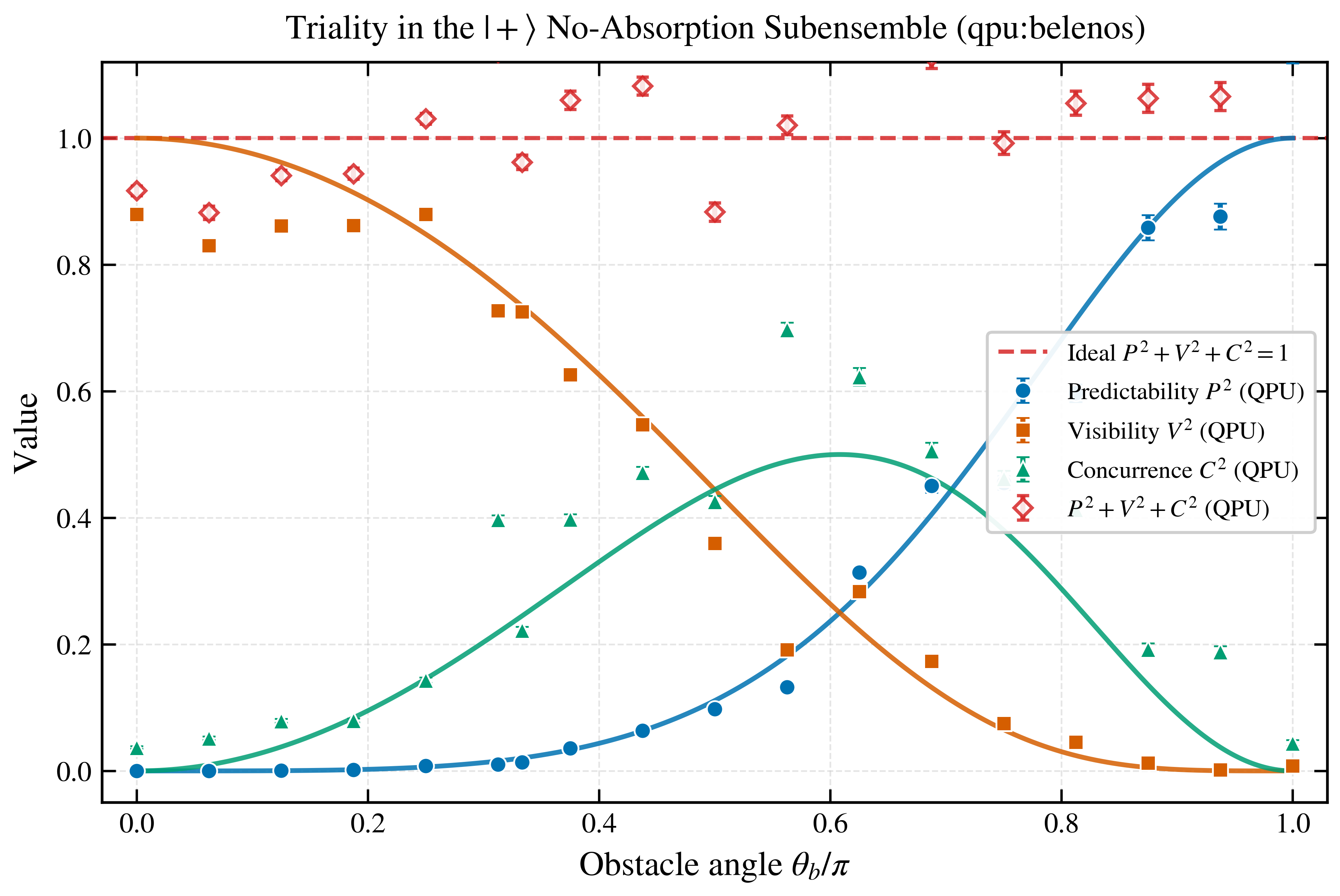}
 \caption{(Color online) Triality relation in the postselected, no-absorption
$|+\rangle_i$ sub-ensemble, measured on the photonic quantum computer (Belenos)
provided by Quandela. Markers show the squared path predictability $P^2$,
squared interference visibility $V^2$ and squared signal--obstacle concurrence
$C^2$ as functions of the obstacle angle $\theta_b$, together with their sum
$P^2+V^2+C^2$ (open diamonds). Solid curves are the analytical predictions
$P=\beta^2/N$, $V=2\alpha^2/N$ and $C=2\alpha\beta/N$, with
$\alpha=\cos(\theta_b/2)$, $\beta=\sin(\theta_b/2)$ and $N=1+\alpha^2$. The dashed red line is the ideal value
$P^2+V^2+C^2=1$. For $\theta_b=0$ the obstacle is absent and the
signal is in a coherent superposition ($V=1$, $P=C=0$). As $\theta_b$ increases,
coherence is transferred into signal--obstacle entanglement and path
predictability, so $V$ decreases while $C$ and $P$ increase. Near
$\theta_b=\pi$ the surviving branch is path-resolved ($P\to1$, $V,C\to0$). The
measured sum scatters about unity, and several points lie above it by more than
the statistical error bars ($\pm1\sigma$). This is attributed to gate errors, readout noise and
finite sampling, and to the fact that $P$, $V$ and $C$ were extracted
separately.}
 \label{fig:triality}
 \end{figure}

For $\theta_b>0$, consider the no-absorption branch conditioned on the idler
outcome $|+\rangle_i$. From Eq.~(10), the state of the signal and obstacle is
\begin{equation}
|\Psi_{\rm no}\rangle=\frac{1}{\sqrt{N}}\Bigl[\alpha|0\rangle_s|M_0\rangle
+e^{i\phi}|1\rangle_s|M_1\rangle\Bigr],\qquad N=1+\alpha^2,
\end{equation}
with obstacle states $|M_0\rangle=|0\rangle_b$ and
$|M_1\rangle=\alpha|0\rangle_b+\beta|1\rangle_b$, whose overlap is
$s=\langle M_0|M_1\rangle=\alpha$. The path probabilities are
$p_0=\alpha^2/N$ and $p_1=1/N$. The partner of the signal is now the obstacle,
so Eqs.~\eqref{eq:P}--\eqref{eq:C} apply with $|c_0|^2\to p_0$,
$|c_1|^2\to p_1$ and $|\gamma|\to s$:
\begin{align}
P&=|p_1-p_0|=\frac{\beta^2}{N},\\
V&=2\sqrt{p_0p_1}\,s=\frac{2\alpha^2}{N},\\
C&=2\sqrt{p_0p_1}\sqrt{1-s^2}=\frac{2\alpha\beta}{N},
\end{align}
where $V$ agrees with Eq.~(15), and
\begin{equation}
P^2+V^2+C^2=\frac{\beta^4+4\alpha^4+4\alpha^2\beta^2}{N^2}
=\frac{(2\alpha^2+\beta^2)^2}{N^2}=1 .
\end{equation}
Here $C$ is the concurrence between the signal and the obstacle. For
$\theta_b=0$ ($\beta=0$) this reduces to the idler-erased result of Sec.~4.2,
$P=0$, $V=1$, $C=0$. As $\theta_b$ increases, coherence is transferred into
signal--obstacle entanglement and path predictability, and $V$ decreases while
$C$ and $P$ grow, as shown in Fig. \ref{fig:triality}. For $\theta_b=\pi$ ($\alpha=0$), the
surviving branch is path-resolved: $P=1$, $V=C=0$.

\section{Verification on a optical quantum computer} \label{sec:ibm_verification}

To examine the validity of complementarity behavior predicted by the analytical model, the proposed four-qubit circuit was implemented on real quantum hardware. Quandela has developed quantum computers based on photonic qubits, where quantum information is encoded in the properties of photons \cite{Heurtel2023Perceval,QuandelaWebsite}. These quantum computers can be accessed via cloud. We have used Belenos quantum computer provided by Quandela to run the circuit and verify the analytical results. 

The hardware experiment was performed for different settings of the obstacle ($\theta_b$). For each value of
$\theta_b$, the interference visibility was obtained independently from
the phase-dependent signal probabilities. The interferometric phase
$\phi$ was varied, and the measured visibility was calculated from the hardware
data. The path distinguishability was determined through a separate measurement
procedure rather than being inferred from the visibility. For each signal path
$k\in\{0,1\}$, the state $\rho_b^{(k)}$ of the obstacle qubit was reconstructed
from measurements in the Pauli $X$, $Y$ and $Z$ bases. From these
path-conditioned states we computed the overlap
\begin{equation}
s=\sqrt{F\!\left(\rho_b^{(0)},\rho_b^{(1)}\right)},\qquad
F(\rho,\sigma)=\Bigl[\mathrm{Tr}\sqrt{\sqrt{\rho}\,\sigma\sqrt{\rho}}\Bigr]^2 ,
\label{eq:overlap}
\end{equation}
which reduces to $s=|\langle M_0|M_1\rangle|=\sqrt{\mathrm{Tr}\,\rho_b^{(0)}\rho_b^{(1)}}$
when the two states are pure. Together with the measured path probabilities
$p_0$ and $p_1$, this gives the UQSD inconclusive probability $Q_{\min}$ of
Eq. (\ref{eq:Qmin}) and the distinguishability
\begin{equation}
D_Q = 1-Q_{\min}(p_0,p_1,s).
\label{eq:DQ_hw}
\end{equation}
Because Eq.~\eqref{eq:overlap} is evaluated on the reconstructed (generally
mixed) states, the measured $s$ is slightly reduced by hardware noise, and the
branch of Eq.~(25) is selected from the measured $p_0$, $p_1$ and $s$. In this
way, visibility and distinguishability were obtained from independent hardware
measurements.

 \begin{figure}[htb]
     \centering
     \includegraphics[width=0.80\linewidth]{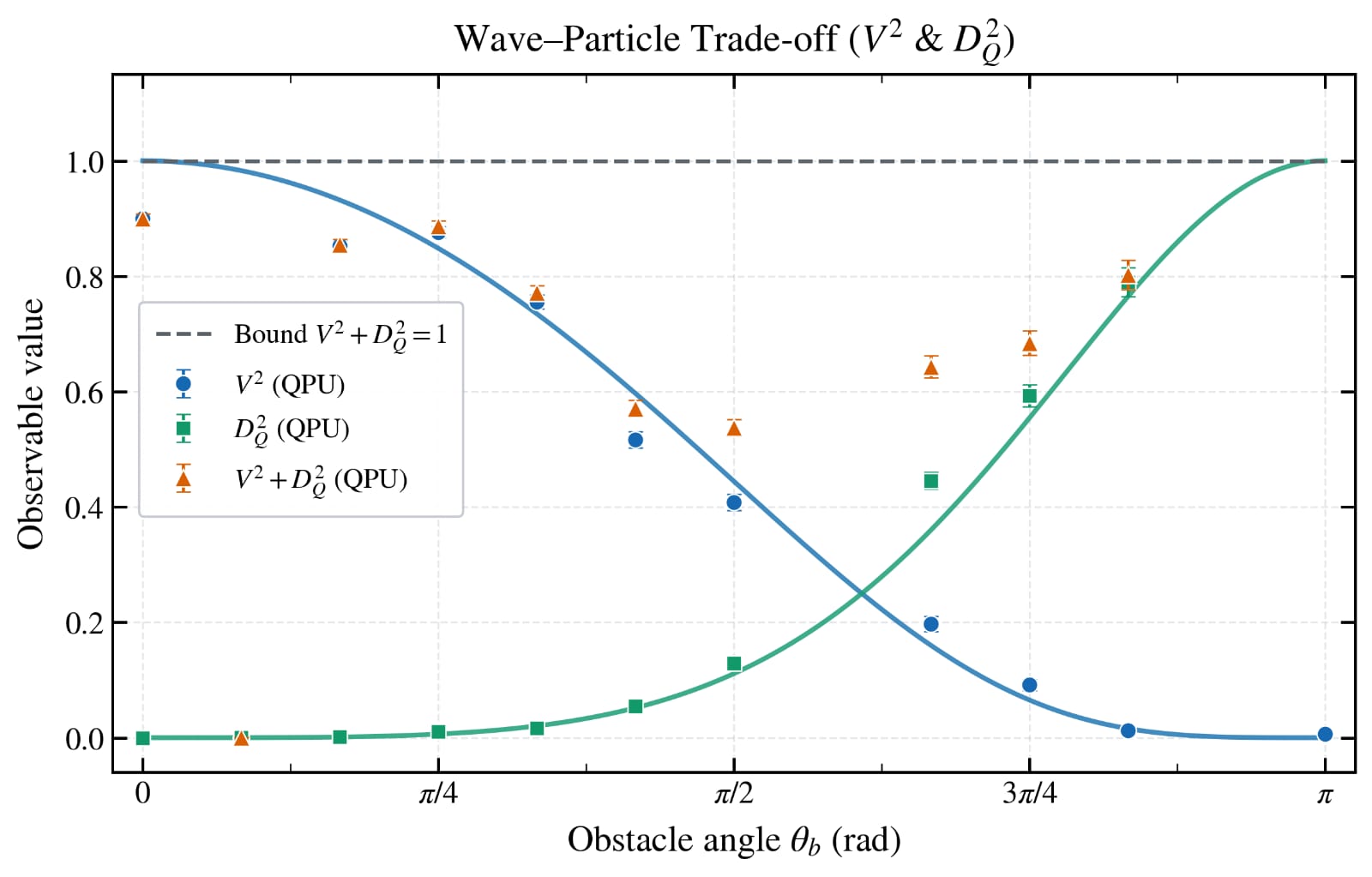}
     \caption{(Color online) Wave--particle trade-off for the quantum-obstacle
    interferometer on the photonic quantum computer (Belenos) provided by Quandela.
    Markers show the squared visibility $V^2$ (extracted from phase-dependent
    signal fringes), the squared UQSD distinguishability $D_Q^2$ (obtained
    independently from tomography of the path-conditioned obstacle states),
    and their sum $V^2+D_Q^2$. Solid curves show the analytical predictions
    $V=2\alpha^2/(1+\alpha^2)$ and $D_Q=\beta^2/(1+\alpha^2)$, with
    $\alpha=\cos(\theta_b/2)$ and $\beta=\sin(\theta_b/2)$. The dashed line marks
    the bound $V^2+D_Q^2=1$. All measured points satisfy
    $V^2+D_Q^2\le 1$, consistent with the complementarity inequality. For
    $\theta_b=0$ and $\theta_b=\pi$ the obstacle is, respectively, absent or fully
    present, the signal and obstacle are unentangled, and the bound is saturated
    in theory. At intermediate angles the theoretical sum lies below unity,
    $V^2+D_Q^2=1-C^2$, where $C=2\alpha\beta/(1+\alpha^2)$ is the
    signal--obstacle concurrence, so the shortfall there reflects
    entanglement between the signal and the obstacle. Deviations of the data from
    the curves, including the sub-unity sum at $\theta_b=0$, are attributed to gate
    errors, decoherence, readout noise, imperfect postselection, and finite
    sampling. }
     \label{fig:ibmvarification.png}
 \end{figure}

Figure~\ref{fig:ibmvarification.png} shows that the real-hardware results
preserve the qualitative complementarity behavior predicted by the
model. For $\theta_b=0$, visibility is close to one while distinguishability is close to zero. With increase in the obstacle angle, we can clearly observe a decrease in interference visibility and a corresponding increase in distinguishability. The real-processor implementation therefore provides independent hardware support for the visibility--distinguishability trade-off predicted by the proposed quantum-obstacle interferometer.

\subsection{Recovery of interference in conditional subensembles on optical quantum hardware}

To further test the delayed-choice quantum eraser protocol, the circuit
was executed on the photonic quantum computer (Balenos) provided by Quandela, while the interferometric
phase $\phi$ was varied. The signal qubit was measured both without
post-selection and after conditioning the data on the idler measurement
outcomes. This allows a direct comparison between the average ensemble
and the conditional subensembles predicted by the quantum eraser
formalism.
 \begin{figure}[htbp]
     \centering
     \includegraphics[width=0.90\linewidth]{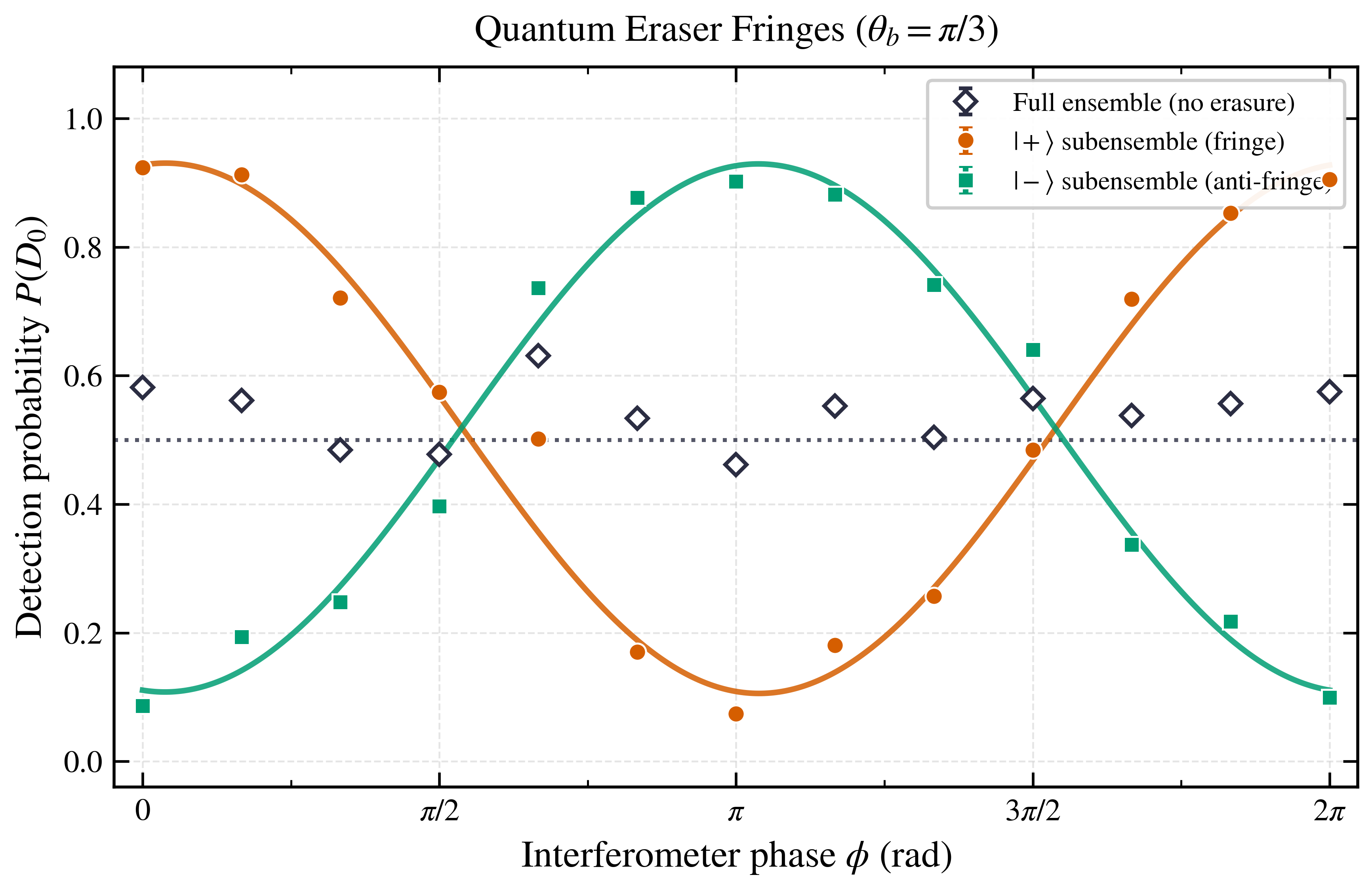}
     \caption{ (Color online) Implementation of the delayed-choice  quantum eraser on photonic quantum computer (Balenos) provided by Quandela.  The orange and green curves represent the two postselected idler subensembles. The average ensemble remains nearly phase independent, whereas complementary fringe and anti-fringe
     patterns emerge after postselection.
     }
     \label{fig:RREAL.png}
 \end{figure}
Figure~\ref{fig:RREAL.png} shows the detector probabilities obtained
from the real quantum processor. When all measurement outcomes are
combined, the signal probability remains approximately constant near
$1/2$, indicating that no observable interference is
present in the average ensemble. This behavior is consistent with the
availability of which-path information encoded in the signal-idler
correlations.

A different behavior emerges when the data are sorted according to the
idler measurement outcomes. The two conditional subensembles exhibit
oscillatory probability distributions with opposite phases. One
subensemble produces a fringe pattern, while the other generates an
anti-fringe pattern. The maxima of one distribution coincide
approximately with the minima of the other, demonstrating their
complementary nature. The existence of these two phase-shifted interference patterns confirms
that coherence is not destroyed by the which-path marking process.
Instead, the coherence is stored within the correlations between the
signal and idler qubits and becomes observable only after conditional
post-selection. When the two subensembles are recombined, their opposite
interference contributions cancel, reproducing the nearly flat
distribution observed in the full ensemble.

Although the interference contrast is slightly reduced compared with the
ideal simulation, the principal quantum-eraser signature remains clearly
visible. The deviations from the theoretical predictions arise from
decoherence, gate imperfections, readout errors, and finite-shot
statistical fluctuations inherent to present-day  quantum hardware. Nevertheless, the observed fringe and anti-fringe patterns
provide direct experimental support for the delayed-choice quantum
eraser mechanism and demonstrate that the recovery of interference can
be observed on contemporary cloud based quantum computers.

\section{Conclusion}\label{sec:conclusion}

In this work, we have investigated a delayed-choice quantum eraser in the presence of a quantum obstacle using a four qubit quantum circuit consisting of signal, idler, obstacle, and absorption-marker qubits. The proposed model combines several fundamental quantum phenomena within a single framework, including wave-particle duality, delayed-choice measurements, quantum erasure, complementarity, and obstacle-controlled decoherence. By treating the obstacle itself as a quantum system prepared in a coherent superposition of absent and present states, the model provides a continuous interpolation between a fully coherent interferometric configuration and a strongly path-distinguishable regime. The complete evolution of four-qubit system was analyzed analytically within the proposed circuit framework. The obstacle induced interaction gives rise to two distinct branches: an absorption branch and a no-absorption branch. The former corresponds to events in which the signal photon encounters the obstacle, while the latter contains the amplitudes that survive and reach the output detectors. The absorption probability increases continuously with the obstacle parameter, accompanied by a corresponding reduction in the no-absorption probability. Notably, the coherence properties of the interferometer are affected even in those realizations where no absorption occurs. This behavior highlights the essence of interaction-free measurement, namely that the potential for interaction alone can influence the observed interference phenomena.

The delayed-choice quantum eraser protocol was implemented by performing basis rotations on the idler qubit after the signal detection event. Interference is absent in the average ensemble and recovered in the sub-ensembles corresponding to the  $|+\rangle$  and $|-\rangle$  outcomes of the idler. The recovery of interference within these post-selected sub-ensembles confirms that coherence is not destroyed but redistributed into quantum correlations between signal and idler subsystems. Consequently, the delayed-choice measurement does not influence recorded events, instead it determines how the correlated data are partitioned and interpreted. A central objective of this work was to quantify the interplay between interference and path knowledge in the presence of a quantum obstacle. The visibility of the interference pattern was obtained from the conditional detector probabilities, while path distinguishability was evaluated using the framework of unambiguous quantum state discrimination. The results reveal a continuous transfer of information between wave-like and particle-like degrees of freedom. As the obstacle parameter increases, interference visibility decreases while distinguishability increases, reflecting the progressive acquisition of which-way information. The quantitative complementarity relation remains satisfied throughout the entire parameter range, demonstrating that the obstacle modifies the distribution of quantum information without violating the fundamental constraints imposed by quantum mechanics.

The presence of the quantum obstacle extends the analysis beyond the usual visibility-distinguishable trade-off by providing another pathway through which coherence and information can be transferred. This naturally leads to a triality framework that includes interference visibility, path predictability, and quantum entanglement. The triality relation therefore offers a broader description of complementarity, particularly in situations where the relevant quantum correlations involve more than the conventional signal and which-way detector. The comparison between average-ensemble and sub-ensemble statistics provides further insight into the structure of quantum interference. This distinction highlights the fundamental role of post-selection: the average ensemble exhibits no observable fringes; the conditional sub-ensemble recovers high-visibility interference patterns with opposite phases. This demonstrates that the disappearance of interference in the full ensemble should not be interpreted as a complete loss of coherence. Instead, the coherence remains encoded within the entangled state and becomes visible only when the appropriate measurement context is chosen.

To verify the theoretical analysis, the proposed model was implemented using Quandela's Belenos photonic quantum processor. Despite the unavoidable effects of noise and limited statistics, the experimental results qualitatively reproduced, with deviations attributed to hardware noise. The observed absorption probabilities, interference recovery in the post-selected sub-ensembles, and visibility-distinguishability behavior were all consistent with the analytical model. These findings highlight the capability of current quantum computing platforms to serve as effective testbeds for studying foundational quantum phenomena. In summary, the present framework builds a unified quantum-circuit description of delayed-choice quantum erasure in the presence of a quantum obstacle. The results show how interaction-free measurement, conditional interference recovery, complementarity, and triality emerge from a common information-theoretic framework. By introducing a quantum-controlled obstacle into the delayed-choice quantum eraser, the work extends existing studies of wave-particle duality and provides new insight into the redistribution of coherence and which-way information in multipartite quantum systems. Future investigations may explore multipath interferometers, higher-dimensional obstacles, partially entangled systems, noisy environments, entanglement-assisted erasure protocols, and generalized complementarity relations involving coherence and entropy-based measures.

\section*{Acknowledgment}
VY thanks Jaypee Institute of Information Technology, Noida for providing the financial support to carry out this research.

\section*{Competing Interests}
Authors declare that they don't have any competing interests.

\section*{Data Availability}
 The code used to produce the results,  the circuits, raw counts, and optical computer job identifiers of  are available from the corresponding author upon reasonable request.

\section*{Authors' Contribution}
SM conceptualized the problem and supervised the work. VY performed all the analysis and computation. All the authors contributed equally in preparing the manuscript.

\bibliographystyle{unsrt}
\bibliography{main}

\end{document}